\documentclass[aps,prl,twocolumn,superscriptaddress,nofootinbib,floatfix]{revtex4-2}
\usepackage{amsmath,amssymb}
\usepackage{graphicx}
\usepackage{booktabs}
\usepackage{xcolor}
\usepackage{eso-pic}
\usepackage[colorlinks,linkcolor=blue,citecolor=blue,urlcolor=blue]{hyperref}
\newcommand{\sh}{\hat s}
\newcommand{\QW}{Q_W^p}
\newcommand{\MSbar}{$\overline{\rm MS}$}
\newcommand{\ee}{\times10^{-3}}
\newcommand{\Hq}{\mathcal H_q}

\begin{document}
\AddToShipoutPictureFG*{\AtPageUpperLeft{\put(-60,-42){\makebox[\paperwidth][r]{FERMILAB-PUB-26-0933-T}}}}

\title{The weak charge of the proton at two loops}

\author{Andrzej Czarnecki}
\affiliation{Department of Physics, University of Alberta, Edmonton, Alberta, Canada T6G 2E1}
\author{Richard J. Hill}
\affiliation{Department of Physics and Astronomy, University of Kentucky, Lexington, KY 40506, USA}
\affiliation{Theoretical Physics Department, Fermilab, Batavia, IL 60510, USA}

\begin{abstract}
The P2 experiment will measure the weak charge of the proton, $\QW$, to 1.8\%, which determines the weak mixing angle at low momentum transfer,
$\sin^2\theta_W$,
 to 0.14\%.
We compute the Standard Model prediction for $\QW$
by matching at two loops onto the low-energy effective field theory below the weak scale, running to 2~GeV with
next-to-leading logarithms and QCD, and taking the hadronic matrix elements at 2~GeV from lattice QCD and
dispersion relations.
We find $\QW=0.0712\pm0.0005\pm0.0006$, where the first error is dominated by the
$\gamma Z$ box and the second is from the parity-violating $\gamma\gamma$ box. 
Relative to the one-loop formula used by P2, the two-loop terms raise $\QW$ by $1.2\ee$, six times the
uncertainty quoted for that formula and about the size of the experimental goal, and correspondingly raise the
extracted value of $\sin^2\theta_W$ by $3\times10^{-4}$.
\end{abstract}

\maketitle

Because the weak interaction violates parity, electrons polarized along their direction of motion
scatter from protons at a
slightly different rate than electrons polarized in the opposite direction. 
In the late 1970s such an asymmetry, measured at SLAC in deep-inelastic scattering from deuterium, confirmed the electroweak theory~\cite{Prescott:1978tm,Prescott:1979dh}. 
Today it is an instrument of precision~\cite{Kumar:2013yoa,Erler:2013xha}. At low
momentum transfer the asymmetry is proportional to the weak charge of the proton, $\QW$, the counterpart of the electric
charge for the exchange of the $Z$ boson. At tree level $\QW=1-4\sin^2\theta_W$, where $\theta_W$ is the weak mixing
angle. Since $\sin^2\theta_W$ lies close to $1/4$, the weak charge is small, about $0.07$. In the Standard Model this
suppression seems accidental, but it acts as a magnifying glass: a new force between electrons and quarks would change $\QW$
noticeably even if it were feeble~\cite{Erler:2003yk}.

\begin{figure}[t]
\includegraphics{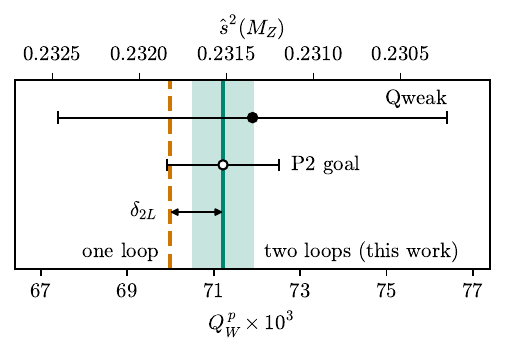}
\caption{The weak charge of the proton. The vertical lines are the Standard Model value for $\sh^2(M_Z)=0.23152$ at two
loops (solid) and from the one-loop formula used by P2 with the same hadronic input (dashed); they differ by
$\delta_{2L}=1.2\ee$, Eq.~\eqref{eq:form}. The band is the uncertainty of the two-loop relation between the weak charge
and the angle. The points are the measurement of Qweak~\cite{Qweak:2018tjf} and the precision goal of
P2~\cite{Becker:2018ggl}, the latter drawn at the two-loop value. The upper axis gives the angle $\sh^2(M_Z)$ that
corresponds to a measured weak charge at two loops.}
\label{fig:qwp}
\end{figure}

The Qweak experiment at Jefferson Lab found $\QW=0.0719(45)$~\cite{Qweak:2018tjf}. The P2 experiment at the new MESA
accelerator in Mainz aims at an uncertainty three times smaller, $1.3\ee$ or 1.8\%~\cite{Becker:2018ggl}
(Fig.~\ref{fig:qwp}). This fixes $\sin^2\theta_W$ to 0.14\% at a momentum transfer of $Q^2=4.5\times10^{-3}$~GeV$^2$.
P2 will probe new interactions of electrons with quarks up to scales of about 50~TeV~\cite{Becker:2018ggl}. It is also
sensitive to light, weakly coupled bosons that mix with the $Z$ and shift the angle at low momentum
transfer~\cite{Davoudiasl:2015bua}. Two planned experiments complement P2. MOLLER will reach a similar precision in
the angle with the weak charge of the electron~\cite{MOLLER:2014iki}. SoLID will measure the axial couplings of the
quarks in deep-inelastic scattering~\cite{JeffersonLabSoLID:2022iod}. Each tests different couplings, so together
they can distinguish extensions of the Standard Model~\cite{Kumar:2013yoa,Becker:2018ggl}. At the $Z$ pole the best
measurements of the angle are comparably precise. The two most precise of them differ by three standard
deviations~\cite{ALEPH:2005ab}, and a measurement of similar precision at the LHC lies between
them~\cite{CMS:2024ony}. 
P2 will be an independent test of comparable weight, far from the $Z$ pole and with different systematic
uncertainties, provided theory relates the angles at the two energies with the same precision.

Such precision challenges the theory. Radiative corrections are partly free of the factor $1-4\sin^2\theta_W$, so the
magnifying glass enlarges them too.
For the weak charge of the electron the two-loop
terms~\cite{Du:2019evk,Erler:2022ckm,Chen:2026qcq,Czarnecki:2026fge} reach two thirds of the goal of MOLLER. P2
interprets its measurement with a one-loop formula~\cite{Erler:2003yk,Becker:2018ggl}, whose ingredients can be chosen
in ways that differ at two loops. For example, the $WW$ and $ZZ$ boxes, a quarter of $\QW$, are $1.4\ee$ smaller with
the fine-structure constant at zero momentum than with its value at the $Z$ mass. This difference is as large as the
goal of P2, and only the two-loop terms decide between the two. So far the two-loop corrections to electron-proton
scattering are known in part: the logarithms summed by the running of the weak mixing
angle~\cite{Erler:2004in,Erler:2017knj}, the reducible diagrams~\cite{Aleksejevs:2025ath} and the parity-violating
exchange of two photons~\cite{Erler:2019rmr}. A conclusive test of the Standard Model requires the complete
set~\cite{Becker:2018ggl,Erler:2019rmr}. The strong interaction adds a difficulty: loops with low momenta involve the
structure of the proton. The largest such term, the $\gamma Z$ box, is known from dispersion
relations~\cite{Erler:2019rmr} and, recently, from lattice QCD~\cite{Zhang:2026utt}.

Here we compute $\QW$ at two loops. We separate scales by matching onto the low-energy effective field theory (LEFT)
of the particles lighter than the $W$. As in Fermi's theory, the weak scale enters only through the strengths of
contact interactions, the Wilson coefficients. We obtain them from the complete two-loop matching at $M_Z$ and the
renormalization-group running to $\mu=2$~GeV. 
The strong interaction at low energy enters through a few matrix elements at $\mu$, which we take from lattice QCD
and dispersion relations. Coefficients and matrix elements can be improved independently. Each depends on $\mu$ and
on the treatment of $\gamma_5$ and of evanescent operators; in $\QW$ these dependences cancel, up to higher orders
that we include in the uncertainty.
Relative to the M\o ller calculation~\cite{Czarnecki:2026fge},
which shares the two-loop algebra and integrals, the new elements are the quark amplitudes with their QCD corrections,
the running of the semileptonic and four-quark operators with QCD, and all hadronic matrix elements. 
The same coefficients enter the weak charges of nuclei, which are probed by atomic parity
violation~\cite{Kumar:2013yoa} and, in a planned experiment at MESA, by electron scattering from
carbon~\cite{Becker:2018ggl}.
Figure~\ref{fig:qwp} shows our prediction for $\QW$: relative to the one-loop formula, the two-loop terms raise it by
about the size of the P2 goal.

\begin{figure}[t]
\includegraphics[width=\columnwidth]{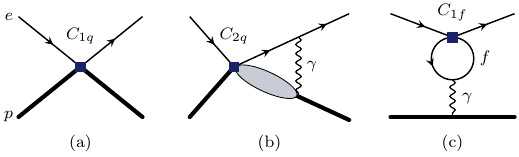}
\caption{The three lines of Eq.~\eqref{eq:main} in the low-energy theory. Squares are four-fermion operators with their
coefficients at $\mu$. Thin lines are the electron, thick lines the proton. (a) The contact interaction. (b) The
$\gamma Z$ box with loop momenta below $\mu$; the shaded area stands for the structure of the proton. (c) A photon
penguin with a closed loop of the fermion $f$; for the light quarks the loop is the hadronic vacuum polarization.}
\label{fig:terms}
\end{figure}

\textit{Effective theory}---Below the weak scale the electron couples to the quarks through
four-fermion operators,
\begin{equation}
\mathcal L=\frac{G_F}{\sqrt2}\sum_q\big[C_{1q}\,\bar e\gamma_\mu\gamma_5e\,\bar q\gamma^\mu q
+C_{2q}\,\bar e\gamma_\mu e\,\bar q\gamma^\mu\gamma_5 q\big]+\dots,
\label{eq:L}
\end{equation}
with coefficients $C_{1q}$ (axial electron, vector quark) and $C_{2q}$ (vector electron, axial quark), and
corresponding operators with leptons and with four quarks. At zero momentum transfer and zero energy, and to first
order in $\alpha$ below $\mu$, the weak charge is
\begin{multline}
\QW=-2\sum_qN_q\,C_{1q}(\mu)\\
-\frac{3\alpha}{\pi}\sum_qC_{2q}(\mu)\Big\{\Hq(\mu_0)
+Q_qN_q\Big[\Big(1-\frac{\alpha_s}{\pi}\Big)\ln\frac{\mu^2}{\mu_0^2}+\frac32\Big]\Big\}\\
-8\pi\alpha\sum_fC_{1f}(\mu)\,\overline\Pi_{\gamma f}(0;\mu),
\label{eq:main}
\end{multline}
with $N_u=2$, $N_d=1$ the quark numbers of the proton. Figure~\ref{fig:terms} shows its three lines as diagrams. The first
line is the tree-level matrix element of the coefficients at $\mu$. The second line is the $\gamma Z$ box with loop
momenta below $\mu$: the axial quark current $C_{2q}$ and a photon exchanged with the electron. Its hadronic part is
\begin{multline}
\Hq(\mu_0)=\int_0^\infty\!\frac{dQ^2}{Q^2}\,\frac{M_Z^2}{M_Z^2+Q^2}\,\widehat M_q(Q^2)\\
-Q_qN_q\Big(1-\frac{\alpha_s}{\pi}\Big)\ln\frac{M_Z^2}{\mu_0^2},
\label{eq:H}
\end{multline}
where $\widehat M_q$ is the first Nachtmann moment of the parity-violating $\gamma Z$ interference structure function per
quark current, elastic and inelastic, and the logarithm removes its perturbative tail above a reference scale,
which we take as $\mu_0=2$~GeV.
The third line holds the photon
penguins: closed loops of a fermion $f$ coupled to the electron through $C_{1f}$, with the vacuum polarization
$\overline\Pi_{\gamma f}$ subtracted at $\mu$; for $f=e$ it includes the open contraction. 
The running of $C_{1q}$ in the first line has two parts, each cancelled by a matrix element: the part due to the
$\gamma Z$ box by the $\ln\mu^2$ of the second line, and the part due to the penguins by the $\mu$ dependence of
$\overline\Pi_{\gamma f}$ in the third line.

We use the \MSbar\ scheme with anticommuting $\gamma_5$ for the open lines. The evanescent operators are defined by
projecting the products of three Dirac matrices onto their four-dimensional traces and removing their matrix elements
by finite counterterms~\cite{Herrlich:1994kh}; in the notation of Ref.~\cite{Hill:2019xqk}, extended to opposite
chirality, this is $a=-3/4$, $b=-3/16$. In this scheme the first line of Eq.~\eqref{eq:main} carries no $\mathcal O(\alpha)$ constant and the
bracket of the second line has $3/2$. 
With the evanescent operators defined as is common in weak decays~\cite{Buras:1992tc}, $-2\sum N_qC_{1q}$ is
$2.4\ee$ smaller, almost twice the P2 goal. In that scheme the first line acquires an $\mathcal O(\alpha)$ constant
and the bracket of the second line a different one; together they compensate the shift, and $\QW$ changes by less
than $0.01\ee$.
The form of Eq.~\eqref{eq:main} for
any $(a,b)$ is in the Supplemental Material~\cite{SupplMat}\nocite{Kelly:2004hm,Gorchtein:2016qtb}.

Three terms of second order are needed at the
present precision. The photon of the penguins meets the proton at $q^2=0$, so its coupling is $\alpha(0)$ rather than
the coupling at $\mu$; this adds $0.31\ee$~\cite{Erler:2017knj}. Second-order logarithms through the four-lepton operators, such as
the electron penguin acting on the running of $C_{1e}$ below $\mu$, add $0.16\ee$, and $\alpha(Q^2)$ inside the box
adds $-0.02\ee$.

\textit{Wilson coefficients}---%
The matching uses the amplitudes $eu\to eu$ and $ed\to ed$ at zero external momenta, where only loop momenta of
the order of $M_W$ contribute. About 6500 two-loop diagrams per quark reduce to vacuum integrals with $M_W$, $M_Z$, $M_H$
and $m_t$; muon decay at two loops supplies the Fermi constant. The algebra, the integrals and the muon decay are those of
the M\o ller calculation~\cite{Czarnecki:2026fge}. The one-loop terms carry the \MSbar\ coupling of the full theory at
$M_Z$; with it the two-loop matching is small. The QCD corrections to the $WW$ and $ZZ$ boxes and to the top-quark loop are
included to $\alpha_s^4$ (the series of the Bjorken sum rule, as in Ref.~\cite{Erler:2019rmr}) and $\alpha_s^2$, respectively.

The running sums the leading logarithms with the running coupling of the LEFT and includes the next-to-leading
logarithms, the two-loop anomalous dimension, QCD in the closed quark loops~\cite{Erler:2017knj} and on the photon
exchanged between the currents, the $\mathcal O(\alpha_s)$ constant of the $b$-quark threshold, and the QCD running of the
four-quark operators at leading logarithm. 
The QCD running of the four-quark operators suppresses the color-singlet part of the charged current, which reaches
$C_{2q}$ through the one-loop penguins; it is free of scheme (row ``four-quark QCD'' of Table~\ref{tab:C}).
Table~\ref{tab:C} gives the coefficients at $\mu=2$~GeV by origin. The running lowers
$-2\sum_qN_qC_{1q}$ by $21\ee$; the next-to-leading terms and QCD together change it by $-2.2\ee$, almost twice the P2
goal.

\begin{table}[t]
\caption{The coefficients at $\mu=2$~GeV in the \MSbar\ scheme of the text, in units of $10^{-3}$, for
$\sh^2(M_Z)=0.23152$ with six quarks. ``Running'' is the LEFT from $M_Z$ to $\mu$, with the leading logarithms (LL)
summed; NLL stands for the next-to-leading ones and includes the scheme terms of the two-loop matching. The last column is the first line of Eq.~\eqref{eq:main}.}
\label{tab:C}
\footnotesize
\begin{ruledtabular}
\begin{tabular}{lrrrrr}
 & $C_{1u}$ & $C_{1d}$ & $C_{2u}$ & $C_{2d}$ & $-2\sum N_qC_{1q}$\\
\hline
tree & $-191.31$ & $345.65$ & $-36.96$ & $36.96$ & $73.92$\\
matching, 1 loop & $-8.46$ & $2.92$ & $-8.86$ & $6.33$ & $28.00$\\
matching, 2 loops & $0.10$ & $-0.22$ & $0.03$ & $-0.13$ & $0.05$\\
running, LL & $6.99$ & $-4.10$ & $6.49$ & $-11.07$ & $-19.77$\\
running, NLL & $0.07$ & $-0.22$ & $0.02$ & $-0.16$ & $0.17$\\
QCD, matching & $0.35$ & $-0.30$ & $0.25$ & $-0.19$ & $-0.81$\\
QCD, running & $0.50$ & $-0.20$ & $0.87$ & $-0.48$ & $-1.60$\\
four-quark QCD & $0.00$ & $0.00$ & $0.29$ & $-1.27$ & $-0.01$\\
\hline
total & $-191.75$ & $343.53$ & $-37.88$ & $29.99$ & $79.95$
\end{tabular}
\end{ruledtabular}
\end{table}

\textit{Checks}---The matching is independent of the gauge parameters of the $W$, the $Z$ and the photon, in all eight
chirality sectors. Its double poles equal the one-loop anomalous dimension of the LEFT applied twice plus the running of its coupling,
and the logarithms of its single poles follow from one-loop quantities. The remaining single poles give the two-loop
anomalous dimension; its part with two photons equals the abelian limit of the result of
Ref.~\cite{Buras:1992tc}. With one gluon, 138 diagrams per quark reproduce the QCD factors of the boxes of
Ref.~\cite{Erler:2003yk}, once the finite renormalization of Larin~\cite{Larin:1993tq} accompanies the product of three
Dirac matrices. The QCD correction of the top-quark loop reproduces the known $\mathcal O(\alpha\alpha_s)$ and
$\mathcal O(\alpha\alpha_s^2)$ corrections to the $\rho$ parameter and to the top-quark decoupling in $\sh^2$. The part of
the one-loop matching proportional to the tree is the one-loop $\rho$ parameter of Ref.~\cite{Czarnecki:1995fw}, to
sixteen digits. With the quark replaced by an electron, the two-loop amplitudes equal the hard part of the M\o ller
calculation~\cite{Czarnecki:2026fge}.

The low-energy side was computed independently, with the one-loop matching of Ref.~\cite{Dekens:2019ept} and the
complete two-loop anomalous dimension of the LEFT~\cite{Aebischer:2025hsx}, both as implemented in
DsixTools~\cite{Celis:2017hod,Fuentes-Martin:2020zaz,DsixTools:TwoLoopLEFT}. With the same one-loop input this running agrees with ours to
$10^{-6}$ in $-2\sum N_qC_{1q}$.
Started from our two-loop matching, it reproduces the contribution of the two-loop
anomalous dimension entry by entry, once its charged-current operator is converted to the open form of the $W$ line
and four sets of entries in DsixTools are corrected. The largest correction, in the two-loop current--current terms of
the semileptonic operators of opposite chirality, is $0.60\ee$ in $\QW$, about half the P2 goal; the others are at most
$0.02\ee$ (Supplemental Material). The final $\QW$ then agrees to $0.001\ee$ once terms beyond the accuracy of the
calculation are treated alike.

The effective theory passes two checks of its own: the scheme dependence of the one-loop matching satisfies the
condition that makes Eq.~\eqref{eq:main} scheme independent, and between $\mu=1.4$ and 4~GeV, with the charm penguin
at its running mass, $\QW$ changes by at most $0.03\ee$, a measure of the higher orders not included.

\textit{Hadronic input}---The box functions $\Hq$ are needed in the isovector channel, with the OPE weight
$Q_uN_u-Q_dN_d=5/3$, and in the isoscalar channel, with weight 1; the tree-level couplings give the isoscalar channel no
weight, but the complete $C_{2q}$ do. Below $2$~GeV$^2$ we take the isovector moment from the dispersive
evaluation~\cite{Erler:2019rmr} and from lattice QCD~\cite{Zhang:2026utt}, with the couplings of those works removed:
$\mathcal H^{(1)}=10.33$ and $7.69$. Above $2$~GeV$^2$ the box is perturbative and part of our calculation. We use the
midpoint, $9.0\pm1.6$, with half the difference and the errors of the inputs as the uncertainty. In the isoscalar channel the elastic part has the singlet
axial charge $\Delta\Sigma=0.33(6)$~\cite{FlavourLatticeAveragingGroupFLAG:2024oxs,HERMES:2006jyl}. The inelastic part is
the isovector one without the $\Delta(1232)$, with a 30\% uncertainty; this gives $\mathcal H^{(0)}=3.6\pm1.2$.

The vacuum polarization enters twice. Through the hadronic contribution to the running of $\alpha$,
$\Delta\alpha^{(5)}_{\rm had}(M_Z^2)$, it fixes $\sh^2(M_Z)$ from $G_\mu$, $M_Z$ and $\alpha$
($\partial\QW/\partial\Delta\alpha^{(5)}_{\rm had}=-1.44$). Through the light-quark penguin it enters as
$\hat\Pi^{(3)}_{\gamma\gamma}(0)$ at $\mu=2$~GeV ($\partial\QW/\partial\hat\Pi^{(3)}_{\gamma\gamma}=-2.49\ee$). Both come from
the same correlator, and a larger vacuum polarization lowers $\QW$ through both, so we take them from the same lattice
calculation~\cite{Conigli:2025qvh}: $\Delta\alpha^{(5)}_{\rm had}(M_Z^2)=0.027813(48)$ and
$\hat\Pi^{(3)}_{\gamma\gamma}(0)=3.715(15)$. 
Then $\sh^2(M_Z)=0.23152$~\cite{Martin:2019lqd}; the Supplemental Material relates it to the angle input used in the
M\o ller calculation~\cite{Czarnecki:2026fge}.
The consistent $e^+e^-$ set~\cite{Keshavarzi:2019abf,Tomalak:2019ibg} gives
$\QW$ higher by $0.58\ee$. It rests on the $\pi^+\pi^-$ data that also produced the tension in the muon anomalous magnetic
moment, which disappears with the lattice vacuum polarization~\cite{Aliberti:2025beg}.

The same penguins act inside the low-energy box: the vector coupling of the electron to the $Z$,
$v_e\propto1-4\sin^2\theta_W$, runs below $\mu$.
We evaluate this
with the lattice $Z\gamma$ correlator~\cite{Conigli:2025qvh}; it lowers $\QW$ by $0.26\ee$.

The parity-violating $\gamma\gamma$ box couples the electron to the anapole moment of the proton, its parity-violating
coupling to the photon. With one photon exchanged the anapole is part of the axial form factor $G_A$. The term of $G_A$ in
the asymmetry vanishes at $Q^2=0$; P2 will measure $G_A$ at backward angles and subtract this term~\cite{Becker:2018ggl}.
With a second photon between the electron and the proton the anapole survives at $Q^2=0$ and belongs to $\QW$. 
A single parameter fixes the anapole in either case: the shift $\delta g_A^{ep}=0.26(43)$ of the axial
charge~\cite{Erler:2019rmr}, the complete radiative correction of the proton's axial coupling.
Its one-quark
part, $0.146$, is the renormalization of $C_{2q}$~\cite{Liu:2007yi} and is already contained in the second line of
Eq.~\eqref{eq:main} and in the running of $v_e$. Only the many-quark part, $0.11(43)$, normalized at
$M_Z$~\cite{Zhu:2000gn,Liu:2007yi}, is added; it gives $-0.15(57)\ee$. So the backward-angle measurement also fixes the
anapole term of $\QW$: $G_A$ known to $0.05$ would reduce its uncertainty from $0.57\ee$ to $0.07\ee$. The $\Delta(1232)$ adds $-2.0\times10^{-6}\,d_\Delta/g_\pi$, with $d_\Delta$ the parity-violating $\Delta N\gamma$
coupling and $g_\pi=3.8\times10^{-8}$, $\pm0.05\ee$ for the value of Qweak~\cite{Qweak:2025loz}.

\textit{Results}---Table~\ref{tab:QW} lists the terms of Eq.~\eqref{eq:main}. With the midpoint box,
\begin{equation}
\QW=0.07121\pm0.00048\pm0.00057,
\label{eq:result}
\end{equation}
where the second error is from $\delta g_A^{ep}$. With the lattice box alone $\QW=0.07092$, and with the dispersive one
$0.07151$, with errors of $\pm0.00031$ and $\pm0.00043$ before the $\gamma\gamma$ box. With the vacuum polarization from
$e^+e^-$ data, $\QW=0.0718$.

\begin{table}[t]
\caption{The terms of Eq.~\eqref{eq:main} at $\mu=\mu_0=2$~GeV and, in the last three rows, the terms beyond it, in
units of $10^{-3}$, with the $\gamma Z$ box below 2~GeV$^2$ from the midpoint, lattice QCD~\cite{Zhang:2026utt} and
dispersion relations~\cite{Erler:2019rmr}, and the lattice vacuum polarization. The penguins carry $\alpha(0)$ and the
box $\alpha(Q^2)$; the charm loop has $m_c(\mu)$ and its $\mathcal O(\alpha_s)$ term. Rows are rounded separately.}
\label{tab:QW}
\footnotesize
\begin{ruledtabular}
\begin{tabular}{lrrr}
 & midpoint & lattice & dispersive\\
\hline
$-2\sum N_qC_{1q}(\mu)$ & $79.95$ & & \\
$\gamma Z$ box below $\mu$ & $2.95$ & $2.62$ & $3.29$\\
penguins $u,d,s$ & $-9.01$ & & \\
penguins $c$, $\mu$, $\tau$ & $-0.98$ & & \\
penguin $e$, closed and open & $-1.44$ & & \\
second-order logarithms & $0.16$ & & \\
running $v_e$ inside the box & $-0.26$ & $-0.22$ & $-0.30$\\
parity-violating $\gamma\gamma$ box & $-0.15$ & & \\
\hline
$\QW$ & $71.21$ & $70.92$ & $71.51$
\end{tabular}
\end{ruledtabular}
\end{table}

The uncertainty $\pm0.48\ee$ is dominated by the $\gamma Z$ box ($\pm0.40$). Next is the relation of $\sh^2(M_Z)$ to
$G_\mu$, $M_Z$ and $\alpha$: its two-loop
evaluations~\cite{Awramik:2006uz,Dubovyk:2019szj,Martin:2019lqd,Degrassi:2014sxa} differ by up to $0.00013$, and we take
$\pm0.00005$, or $\pm0.20$ in $\QW$. This line does not enter $\delta_{2L}$ or the angle that P2 extracts. The other
sources are the lattice vacuum
polarization ($\pm0.11$, the two inputs added linearly), the parameters of the matching ($M_Z$, $\alpha_s$, $m_t$:
$\pm0.08$), terms beyond two loops ($\pm0.08$), the four-quark operators beyond the leading logarithm ($\pm0.07$), the
running ($\pm0.03$), the running of $v_e$ inside the box ($\pm0.03$), the $\mathcal O(\alpha\alpha_s)$ constant of the box
($\pm0.03$) and the singlet axial current ($\pm0.007$). 
The Supplemental Material describes each line.
For P2, which
constrains $\delta g_A^{ep}$ and $d_\Delta$ itself, and for later updates of the vacuum polarization, we give $\QW$
linear in these inputs,
\begin{multline}
\QW=(0.07136\pm0.00048)-1.34\ee\,(\delta g_A^{ep}-0.146)\\
-2.0\times10^{-6}\,\frac{d_\Delta}{g_\pi}-1.44\big[\Delta\alpha^{(5)}_{\rm had}(M_Z^2)-0.02781\big]\\
-2.49\ee\big[\hat\Pi^{(3)}_{\gamma\gamma}(0)-3.715\big].
\label{eq:linear}
\end{multline}
Here $\delta g_A^{ep}$ is the complete correction, as P2 would determine it. The last two terms must be varied together. If $\sh^2(M_Z)$ is used as the input in place of
$\Delta\alpha^{(5)}_{\rm had}$, the corresponding term is $-4.03\,[\sh^2(M_Z)-0.23152]$, and the uncertainty is
$\pm0.00044$.

\textit{Relation to the one-loop formula}---P2 interprets its measurement with the one-loop formula of
Ref.~\cite{Erler:2003yk} [Eq.~(79) of Ref.~\cite{Becker:2018ggl}],
\begin{multline}
\QW=(\rho_{NC}+\Delta_e)\big[1-4s^2(0)+\Delta'_e\big]\\
+\Box_{WW}+\Box_{ZZ}+\Box_{\gamma Z}+\delta_{2L},
\label{eq:form}
\end{multline}
to which our result adds the shift $\delta_{2L}$. With the inputs of the 2024 Review of Particle
Physics~\cite{ParticleDataGroup:2024cfk} in the one-loop terms, Eq.~\eqref{eq:main} gives $\delta_{2L}=(1.23\pm0.13)\ee$
with the midpoint box, and within $0.01\ee$ of this with the lattice and dispersive boxes.
This is about the P2 goal (Fig.~\ref{fig:qwp}). Since $\partial\QW/\partial s^2(0)=-4.00$,
$\delta_{2L}$ raises the weak mixing angle extracted from a measurement by $3.1\times10^{-4}$. 
Two-loop electroweak terms contribute $1.43\ee$ to $\delta_{2L}$, the largest being the leading logarithms between
$M_Z$ and $\mu$ ($0.78\ee$) and the box below $\mu$ with the complete couplings ($0.56\ee$), and QCD contributes
$-0.23\ee$; the two-loop matching at the weak scale gives $0.11\ee$ once the one-loop terms carry the coupling of that
scale. The Supplemental Material lists all terms.
With the inputs of the Review the one-loop formula gives $0.0705(2)$, the value quoted there.
The
two-loop terms raise it to $0.0717$, and the choices of input listed in the Supplemental Material bring it to
Eq.~\eqref{eq:result}. The largest are the dispersive box in place of the midpoint ($+0.30\ee$), the Review's
$\sh^2(M_Z)=0.23147$ ($+0.20\ee$) and the $\gamma\gamma$ box ($+0.15\ee$).

\textit{Conclusions}---The two-loop electroweak corrections to the weak charge of the proton are of the size of the
P2 goal. 
In the LEFT they separate into Wilson coefficients, computed here through two loops, and matrix elements at 2~GeV from
lattice QCD and dispersion relations.
The two-loop matching shares its algebra with the M\o ller calculation; the QCD of the running,
the $\gamma Z$ box and the anapole term are specific to the proton. The remaining uncertainty is hadronic: the
$\gamma Z$ box, where the lattice and dispersive evaluations differ by $0.6\ee$ in $\QW$, and the $\gamma\gamma$ box,
which P2 constrains through the anapole moment. With the lattice box alone and the anapole from P2, the theory error
would be a quarter of the experimental goal. As for the muon anomalous magnetic moment, the vacuum polarization can be
taken from lattice QCD or from $e^+e^-$ data; the data raise $\QW$ by $0.6\ee$. MOLLER and P2 will measure the weak mixing angle at low energy, with electrons
alone and with protons, about as precisely as the best measurements at the $Z$ pole. Half a century after confirming
the electroweak theory at SLAC, parity violation in electron scattering will test it at the level of its two-loop
corrections.

\begin{acknowledgments}
A.C.\ was supported by the Natural Sciences and Engineering Research Council of Canada (NSERC).
This research was enabled in part by support provided by Calcul Qu\'ebec
(\href{https://www.calculquebec.ca}{calculquebec.ca}) and the Digital Research Alliance of Canada
(\href{https://alliancecan.ca}{alliancecan.ca}).
This work was supported by the U.S. Department of Energy, Office of Science, Office of High Energy Physics, under Award
DE-SC0019095. This work was produced by Fermi Forward Discovery Group, LLC under Contract No.~89243024CSC000002 with the
U.S. Department of Energy, Office of Science, Office of High Energy Physics.
This work made substantive use of AI systems: the models Claude Opus~5.5, Claude Fable~5.1 and Claude Fable~5.2
(Anthropic). Following instructions of the authors, they wrote and ran the programs for computer algebra and for the
numerical evaluation, carried out the algebra of the calculation, took part in the survey and comparison with the
literature, and prepared a first draft of the text. The authors chose the method, the approximations and the input
parameters, and rewrote the text. The results were verified by the checks listed above, including two independent
evaluations of the low-energy side. The authors take full responsibility for the content of this Letter.
\end{acknowledgments}

\textit{Data availability}---The data and the program that support the findings of this article are openly
available in the Supplemental Material~\cite{SupplMat} and as ancillary files of the arXiv version of this Letter.

\bibliography{P2PRL}

\end{document}


\title{Supplemental Material: The weak charge of the proton at two loops}
\author{Andrzej Czarnecki}
\affiliation{Department of Physics, University of Alberta, Edmonton, Alberta, Canada T6G 2E1}
\author{Richard J. Hill}
\affiliation{Department of Physics and Astronomy, University of Kentucky, Lexington, KY 40506, USA}
\affiliation{Theoretical Physics Department, Fermilab, Batavia, IL 60510, USA}
\maketitle

Equation numbers without the prefix S refer to the Letter.

\section*{S1. The prediction in a general evanescent scheme}

The evanescent operators $E_{LL}$ and $E_{LR}$ of the lepton--quark and lepton--lepton sectors are fixed by two numbers,
$a$ for operators of equal chirality and $b$ for opposite chirality, in $d=4-2\epsilon$ dimensions:
\begin{align*}
\gamma^\alpha\gamma^\rho\gamma^\beta P_L\otimes\gamma_\beta\gamma_\rho\gamma_\alpha P_L
&=4\,[1+a(4-d)]\,\gamma^\mu P_L\otimes\gamma_\mu P_L+E_{LL},\\
\gamma^\alpha\gamma^\rho\gamma^\beta P_L\otimes\gamma_\beta\gamma_\rho\gamma_\alpha P_R
&=16\,[1+b(4-d)]\,\gamma^\mu P_L\otimes\gamma_\mu P_R+E_{LR},
\end{align*}
and their parity images with the same $a$ and $b$; the first is Eq.~(12) of Ref.~\cite{Hill:2019xqk}. In a general
scheme Eq.~(2) reads
\begin{multline}
\QW=-2\sum_qN_q\,C_{1q}(\mu)\Big[1-\frac{\alpha}{4\pi}Q_q\,(6+4a+16b)\Big]\\
-\frac{3\alpha}{\pi}\sum_qC_{2q}(\mu)\Big\{\Hq(\mu_0)
+Q_qN_q\Big[\Big(1-\frac{\alpha_s}{\pi}\Big)\ln\frac{\mu^2}{\mu_0^2}+1+\frac{3-4a+16b}{6}\Big]\Big\}
-8\pi\alpha\sum_fC_{1f}(\mu)\,\overline\Pi_{\gamma f}(0;\mu).
\label{eq:Sgen}
\end{multline}
The Letter uses the trace projection, $a=-3/4$, $b=-3/16$; the projection usual in weak decays~\cite{Buras:1992tc} is
$a=-1$, $b=-1/2$. A change of scheme is the finite renormalization
\begin{equation}
\delta C_{1q}=\frac{\alpha}{4\pi}Q_q\big[(4\Delta a+16\Delta b)\,C_{1q}+(4\Delta a-16\Delta b)\,C_{2q}\big],
\label{eq:Sdelta}
\end{equation}
so that
\begin{equation}
\bar C_{1q}(\mu)=C_{1q}(\mu)\Big[1-\frac{\alpha}{4\pi}Q_q(4a+16b)\Big]-\frac{\alpha}{4\pi}Q_q(4a-16b)\,C_{2q}(\mu)
\end{equation}
is scheme independent. The two-loop anomalous dimension changes correspondingly,
$\gamma'^{(2)}=\gamma^{(2)}+[r,\gamma^{(1)}]+2\beta_0r$, where $\delta C=\frac{\alpha}{4\pi}rC$ is the finite renormalization
of Eq.~(\ref{eq:Sdelta}). With $C_{XY}$ the coefficient of the operator of lepton chirality $X$ and quark chirality $Y$, the
two-loop matching satisfies the condition this implies,
$\partial C^{(2)}_{XX}/\partial a=-8\frac{\alpha}{4\pi}Q_\ell Q_qC^{(1)}_{XX}$ and
$\partial C^{(2)}_{X\neq Y}/\partial b=-32\frac{\alpha}{4\pi}Q_\ell Q_qC^{(1)}_{XY}$, with the evanescent coefficients kept
symbolic. Evaluated with the same inputs at $\mu=2$~GeV, the projection of Ref.~\cite{Buras:1992tc} lowers $-2\sum N_qC_{1q}$ by
$2.36\ee$; the constant of the first line adds $2.65\ee$ and the second line falls by $0.29\ee$, so $\QW$ is unchanged to
$0.006\ee$ between the two projections.

The dependence on $\mu$ cancels between the second line and the running of $C_{1q}$ by the $\gamma Z$ box,
$\partial C_{1q}/\partial\ln\mu^2=-\frac{6\alpha}{4\pi}Q_qC_{2q}$; the third line cancels the penguin part of the running.
The dependence on $\mu_0$ cancels between $\Hq(\mu_0)$ and $\ln\mu_0^2$. The $\mathcal O(\alpha\alpha_s)$ constant of the
$\gamma Z$ box is the same at $M_Z$ and below $\mu_0$ and cancels; the factor $1-\alpha_s/\pi$ multiplies only the
logarithm.

\section*{S2. The matching at the weak scale}

Table~\ref{tab:SMZ} gives the coefficients at $\bar\mu=M_Z$ by source. The inputs are the pole masses $M_Z=91.1880$,
$m_t=172.57$ and $M_H=125.20$~GeV, $\alpha_s(M_Z)=0.1180$ and $\sh^2(M_Z)=0.23152$ (\MSbar, six quarks). The
normalization is to $G_\mu$ through muon decay at two loops, and $M_W=\hat c\,M_Z$ inside the loops. The one-loop matching carries the
\MSbar\ coupling of the full theory with six quarks, $\hat\alpha^{(6)}(M_Z)=1/128.110$. The LEFT starts from
$\alpha(M_Z)=1/127.730$, with the $W$ and the top quark decoupled.

The top quark in the $W$ loops of the $b$ quark shifts $C_{1b}$ relative to $C_{1d}$ by
$\Delta C_{1b}=-\frac{\alpha}{2\pi s^2}Y_0(x_t)=-0.00558$, where $x_t=m_t^2/M_W^2$ and
$Y_0(x)=\frac x8\big[\frac{x-4}{x-1}+\frac{3x\ln x}{(x-1)^2}\big]$ is the gauge-independent combination of
the $Z$ penguin and the $WW$ box. The QCD correction of the top-quark loop is a shift of $\rho$ and of $\kappa\sh^2$:
$\delta\rho=-1.080\ee$ and $\delta(\kappa\sh^2)=+0.0134\ee$. These reproduce
$\delta\rho=3x[-2.8599\,a_s-14.594\,a_s^2]=-1.075\ee$, with $x=G_Fm_t^2/(8\sqrt2\pi^2)$ and $a_s=\alpha_s(m_t)/\pi$ (the matching
normalizes $x$ with $\hat\alpha^{(6)}(M_Z)/(\sh^2\hat c^2M_Z^2)$ in place of $\sqrt2G_F/\pi$, larger by $0.5\%$), and the
top-quark decoupling in $\sh^2$, $-c_t\,a_s[\ln(M_Z^2/m_t^2)+15/4]=+0.0134\ee$, with $c_t$ the top-quark share of
$d\sh^2/d\ln\mu^2$.

\begin{table}[htbp]
\caption{The coefficients at $\bar\mu=M_Z$ by source, in units of $10^{-3}$, trace projection. The last column is
$-2(2C_{1u}+C_{1d})$. The $\mathcal O(\alpha\alpha_s)$ constant $K$ of the $\gamma Z$ box ($-0.0043$, $-0.0022$, $-0.0223$,
$-0.0202$ at $\alpha_s(M_Z)$) is kept apart, with $-K$ below $\mu$. Slopes for another angle:
$\partial/\partial\sh^2=1.347$, $-0.670$, $2.018$, $-2.000$ for the four totals.}
\label{tab:SMZ}
\begin{ruledtabular}
\begin{tabular}{lrrrrr}
 & $C_{1u}$ & $C_{1d}$ & $C_{2u}$ & $C_{2d}$ & $\QW$\\
\hline
tree & $-191.3067$ & $345.6533$ & $-36.9600$ & $36.9600$ & $73.9200$\\
one loop, $\hat\alpha^{(6)}$ & $-8.4606$ & $2.9222$ & $-8.8645$ & $6.3314$ & $27.9978$\\
one gluon on the $WW$ box & $0.1008$ & $0.0504$ & $0.1008$ & $0.0504$ & $-0.5039$\\
one gluon on the $ZZ$ box & $0.0095$ & $0.0171$ & $0.0021$ & $0.0027$ & $-0.0720$\\
$WW$, $ZZ$ beyond one gluon (to $\alpha_s^4$) & $0.0197$ & $0.0118$ & $0.0186$ & $0.0095$ & $-0.1024$\\
$\mathcal O(\alpha\alpha_s)$, rest & $0$ & $0$ & $0.0569$ & $-0.1871$ & $0$\\
QCD in the top-quark loop (to $\alpha_s^2$) & $0.2244$ & $-0.3821$ & $0.0668$ & $-0.0668$ & $-0.1335$\\
two loops, closed fermion loops & $0.1315$ & $-0.2142$ & $0.0913$ & $-0.0982$ & $-0.0976$\\
two loops, no closed fermion loop & $-0.0341$ & $-0.0079$ & $-0.0578$ & $-0.0283$ & $0.1522$\\
two loops, scheme terms & $-0.0016$ & $-0.0217$ & $0.0077$ & $-0.0141$ & $0.0498$\\
\hline
total, trace projection & $-199.3171$ & $348.0290$ & $-45.5382$ & $42.9596$ & $101.2104$\\
total, projection of Ref.~\cite{Buras:1992tc} & $-198.8973$ & $348.4257$ & $-45.7553$ & $42.7247$ & $98.7376$
\end{tabular}
\end{ruledtabular}
\end{table}

\section*{S3. The running and the terms of second order below $\mu$}

The running from $M_Z$ to $\mu=2$~GeV sums the leading logarithms with the running coupling of the LEFT and includes the
next-to-leading logarithms, from the two-loop anomalous dimension and from the one-loop anomalous dimension acting on the
one-loop matching. It also includes the one-loop anomalous dimension acting on the $\mathcal O(\epsilon)$ part of the
one-loop matching, QCD in the closed quark loops with the \MSbar\ coefficient $\frac{125}{48}-\frac{11}{72}n_f$, one gluon
on the photon between the electron and a quark, the $b$-quark threshold at $m_b(m_b)$ with the constant
$\frac{13}{12}\alpha_s/\pi$ of the vector correlator~\cite{Erler:2017knj}, and the QCD running of the four-quark operators
at leading logarithm (below). At
$\mu=2$~GeV, $1/\alpha=133.275$; the same running gives $1/\alpha(m_\tau)=133.444$, against $133.450(6)$ in
Ref.~\cite{ParticleDataGroup:2024cfk}. The coefficients at 2~GeV are $C_{1u}=-0.19175$, $C_{1d}=0.34353$,
$C_{2u}=-0.03788$, $C_{2d}=0.02999$, $C_{1c}=-0.19220$ and $C_{1\ell}=0.02900$ for $\ell=e,\mu,\tau$.

An independent running uses the complete NDR two-loop anomalous dimension of the LEFT~\cite{Aebischer:2025hsx}, converted
to the trace projection as in S1. Its charged-current operator is the Fierz-rearranged (closed) form, whose penguin has the
\MSbar\ constant $\frac53$ in place of the $\frac23$ of the open form of our matching (S6); we convert it to the open form. In its implementation in DsixTools (branch Two-loop-LEFT, file \texttt{BetaLEFT.m} as of 30 December
2025~\cite{DsixTools:TwoLoopLEFT}) four sets of entries needed correction:
(i) the current--current two-loop terms in the semileptonic opposite-chirality classes ($+0.60\ee$ in $\QW$);
(ii) a $b$-quark loop coefficient that violates flavor symmetry ($0.02\ee$);
(iii) double penguins into $C_{1q}$ from operators whose lepton loop reaches the electron only through a photon (the electron-free
four-lepton operators and the $\mu$--$q$, $\tau$--$q$ operators): the photon couples vectorially to the electron, so these entries must
vanish in $C_{1q}$, but in that implementation they do not ($+0.0005\ee$ and $+0.0083\ee$);
(iv) the two-loop closed-loop entries of the $e$--$f$ operators into $C_{1q}$, with $f$ a lepton ($+0.0021\ee$) or a quark ($-0.0130\ee$).
We computed this class on shell, graph by graph (the triangle with a photon between the electron line and the loop, the loop returning
its photon to the electron line, the photon inside the loop, and for $f=e$ the open contraction), for a loop of any charge and color,
and it agrees part by part with the two-loop anomalous dimension used for Eq.~(2). With (i)--(iv) corrected and the charged current
converted, the entries of Ref.~\cite{Aebischer:2025hsx} into $C_{1q}$ from the operators present at tree level agree exactly
with those used for Eq.~(2). We have reported (i)--(iv) to the authors of Ref.~\cite{Aebischer:2025hsx}.

The independent running with these corrections, started from the two-loop matching at $M_Z$ (converted from the trace projection with the
running coupling at $M_Z$, as the scheme change requires), reproduces the coefficients above to $0.001\ee$ in $\QW$, $C_{2q}$
included through the box, once the terms beyond the accuracy of the calculation are treated alike. Three treatments differ
between the two runnings. (a) The two-loop anomalous dimension acts here on the coefficients at $M_Z$ at fixed order; the
independent running sums it and lets it act on the running coefficients, including those of the four-quark operators as they
run under QCD (a term $\alpha^2\alpha_sL^2$). (b) The independent running also runs the second-order terms of the matching.
(c) The QCD of the closed quark loops of the four-quark operators: here the factor $k_f=1+\alpha_s/\pi+\dots$ of the vector
correlator multiplies their closed loops only, not the open contraction of the operators of one flavor or the penguin of the
open $W$ line; the $\mathcal O(\alpha\alpha_s)$ entries of Ref.~\cite{Aebischer:2025hsx} for these operators instead give
$\QW$ higher by $0.05\ee$ at 2~GeV, mostly through $C_{2q}$ in the box. For a conserved vector current $k_f$ is the complete
correction; for a four-quark operator gluons also join the loop to the other quark line, which depends on the scheme of the
operator and is compensated only by its $\mathcal O(\alpha_s)$ matching at $M_Z$, contained in neither calculation. Treatments
(a) and (c) are the line ``four-quark operators beyond LL'' of Table~\ref{tab:Serr}; (b) is of third order.

The QCD running of the four-quark operators at leading logarithm is included in the prediction. It moves $C_{2u}$ and $C_{2d}$ at
2~GeV by $+0.29\ee$ and $-1.27\ee$, and $-2(2C_{1u}+C_{1d})$ by $-0.011\ee$; the independent running gives $+0.31$, $-1.25$
and $-0.012$. QCD running suppresses the color-singlet part of
the charged-current operator, the part that acts on the semileptonic coefficients through the one-loop anomalous dimension.
The QCD penguins of its color-octet part make one-flavor operators whose color-singlet parts compensate about 30\% of the
suppression. The effect is of order $\alpha\alpha_sL^2$ in $C_{2q}$, needs one-loop entries only and is
free of scheme. In $\QW$ it gives $-0.058\ee$ with the midpoint box
($-0.053$ lattice, $-0.063$ dispersive), mostly through the second line of Eq.~(2), and it roughly halves the $\mu$
dependence of $\QW$ (Table~\ref{tab:Schecks}).

The $\alpha_s^2$ entries of Ref.~\cite{Aebischer:2025hsx} among the lepton--quark operators are the two-loop running of the
singlet axial current, $\gamma=-6C_Fn_f(\alpha_s/4\pi)^2$. Between $M_Z$ and $m_b$ it acts on the $b$ quark, whose doublet
partner, the top quark, is decoupled; below $m_b$ the singlet sum $\sum_qC_{2q}$ over $u$, $d$, $s$, $c$ vanishes at
tree level but not once the one-loop matching and the running
break the tree relation. Both runnings agree on it: $C_{2u}$ and $C_{2d}$ move alike by $-0.10\ee$ at 2~GeV ($-0.065\ee$ when
the four-quark operators also run under QCD, which changes the sum that feeds it), and $\QW$ by $+0.006$ to $+0.007\ee$.
On its own this running depends on the scale and the scheme of the singlet axial current. The dependence cancels only
together with the $\mathcal O(\alpha_s^2)$ top-quark terms in the matching at $M_Z$ and the singlet part of the box (the
proton's $\Delta\Sigma$) in the same scheme. Neither is in hand, so we carry the effect as a line of the uncertainty.

The terms of second order below $\mu$ that Eq.~(2) needs are:
(i) the photon of the penguins meets the proton at $q^2=0$, and the vacuum-polarization chain on it turns $\alpha(\mu)$
into $\alpha(0)$, exactly for closed loops: $+0.31\ee$;
(ii) second-order logarithms through the four-lepton operators: the open electron loop acting on $C_{1e}$ as the closed
loops change it below $\mu$ ($+0.103$: quark loops $+0.095$, lepton loops $+0.008$), on the change it makes itself ($+0.005$), and a
penguin after the photon between the currents of the four-lepton operators ($+0.047$): $+0.155\ee$;
(iii) $\alpha(Q^2)$ inside the box, with mean $1/134.6$ on the hadronic integrals: $-0.02\ee$.
In a model with free quarks below $\mu$, where the logarithms can be summed down to the electron mass, Eq.~(2) plus these
terms and the running of $v_e$ inside the box (Table~II of the Letter) reproduces the summed result to $0.02\ee$. The
remaining terms of second order, with a photon between the electron and a quark, need hadronic matrix elements beyond
the vacuum polarization and the box functions of Eq.~(3); they are counted in the uncertainty (S5).
The quark loops of (ii) are those of this model, with $u$, $d$, $s$ from $0.19$~GeV;
with the threshold set to reproduce the lattice vacuum polarization, $0.12$~GeV, (ii) would be larger by $0.01\ee$.
The electron penguin carries the one-loop constant of the open contraction, $\frac23[\ln(\mu^2/m_e^2)-1]$, which, with the
$\frac76$ of the matching at $M_Z$, gives the constant $\frac16$ of $\Delta'_e$, the electron-anapole term of
Ref.~\cite{Erler:2003yk}.

\section*{S4. Hadronic input}

\textit{The $\gamma Z$ box.} Table~\ref{tab:SH} gives the box functions of Eq.~(3) in the three isospin channels,
$\sum_qC_{2q}\Hq=C_2^{(1)}\mathcal H^{(1)}+C_2^{(0)}\mathcal H^{(0)}+C_{2s}\mathcal H_s$, with
$C_2^{(1,0)}=\frac12(C_{2u}\mp C_{2d})$. The published boxes~\cite{Erler:2019rmr,Zhang:2026utt} are converted by removing
their couplings, $\alpha(Q^2)$ and the running electron coupling $v_e(Q^2)$, below $Q_0^2=2$~GeV$^2$; the lattice
evaluation uses fixed couplings in this region and the running ones above it. The elastic part uses the Kelly magnetic
form factor~\cite{Kelly:2004hm} and a dipole axial form factor. The isoscalar elastic part has
$\Delta u+\Delta d=\Delta\Sigma-\Delta s=0.38(7)$, with $\Delta\Sigma=0.33(6)$~\cite{FlavourLatticeAveragingGroupFLAG:2024oxs}
and $\Delta s=-0.05(3)$~\cite{HERMES:2006jyl}. The isoscalar inelastic part is the isovector one per unit OPE weight times
$\frac35(1-f_\Delta)$, $f_\Delta=2.3/9.5$ the $\Delta(1232)$ share, with 30\% uncertainty.

\begin{table}[htbp]
\caption{The box functions at $\mu_0=2$~GeV and their contribution to $\QW$.}
\label{tab:SH}
\begin{ruledtabular}
\begin{tabular}{lccc}
 & dispersive~\cite{Erler:2019rmr} & lattice~\cite{Zhang:2026utt} & used (midpoint)\\
\hline
published $\square^A_{\gamma Z}(E=0)$ $[10^{-3}]$ & $4.60(21)$ & $4.11(9)$ & \\
$\mathcal H^{(1)}$ & $10.33\pm1.32$ & $7.69\pm0.58$ & $9.0\pm1.6$\\
$\mathcal H^{(0)}$ & $4.24\pm1.02$ & $3.03\pm0.55$ & $3.64\pm1.19$\\
$\mathcal H_s$ & $-0.14\pm0.16$ & $-0.14\pm0.16$ & $-0.14\pm0.16$\\
second line of Eq.~(2) $[10^{-3}]$ & $3.29$ & $2.62$ & $2.95$\\
its uncertainty $[10^{-3}]$ & $\pm0.33$ & $\pm0.15$ & $\pm0.40$
\end{tabular}
\end{ruledtabular}
\end{table}

\textit{Running electron coupling inside the box.} The photon penguins also act inside the low-energy box, where they
make the vector coupling of the electron run below $\mu$. With the lattice $Z\gamma$ correlator~\cite{Conigli:2025qvh},
$\Delta s^2_{\rm had}(Q)-\Delta s^2_{\rm had}(0)=-4\pi\alpha\,\overline\Pi^{Z\gamma}(Q^2)$, this gives $-0.26\ee$ with the
midpoint box ($-0.22$ lattice, $-0.30$ dispersive), with $\pm0.03\ee$ from the correlator, the $C_{2q}$ factor and the
normalization of the box. The box after the open contraction of the four-quark operators, the part of this effect that does
not factorize, is in the line ``beyond two loops'' (S5).

\textit{Vacuum polarization.} Table~\ref{tab:Shvp} compares the lattice and $e^+e^-$ inputs. The two lattice inputs come
from the same calculation and their errors are correlated; added linearly they give $\pm0.11\ee$.

\begin{table}[htbp]
\caption{The two inputs from the light-quark vector correlator and their effect on $\QW$ $[10^{-3}]$.}
\label{tab:Shvp}
\begin{ruledtabular}
\begin{tabular}{lccc}
 & $\partial\QW/\partial(\cdot)$ & lattice~\cite{Conigli:2025qvh} & $e^+e^-$~\cite{Keshavarzi:2019abf,Tomalak:2019ibg}\\
\hline
$\Delta\alpha^{(5)}_{\rm had}(M_Z^2)$ & $-1.44$ & $0.027813(48)$ & $0.02761(11)$ \\
$\hat\Pi^{(3)}_{\gamma\gamma}(0)$, $\mu=2$~GeV & $-2.49\ee$ & $3.715(15)$ & $3.597(21)$\\
shift of $\QW$ from lattice to $e^+e^-$ & & & $+0.29+0.29=+0.58$
\end{tabular}
\end{ruledtabular}
\end{table}

\textit{The parity-violating $\gamma\gamma$ box.} The box is $-1.34\ee$ per unit $\delta g_A^{ep}$, normalized at $M_Z$. The
published $\delta g_A^{ep}=0.26(43)$~\cite{Erler:2019rmr} is the complete radiative correction of the axial coupling of the proton,
$-g_AR_A^{T=1}+\frac12(3F-D)R_A^{T=0}$~\cite{Gorchtein:2016qtb}, with the $R_A$ of Ref.~\cite{Liu:2007yi} (\MSbar, $\sh^2_Z=0.23122$):
one quark, $R_A^{T=1}=-0.172$, $R_A^{T=0}=-0.253$, $\delta g_A^{ep}=0.146$; many quarks, $-0.086\pm0.34$, $+0.014\pm0.19$, $0.11\pm0.43$. The one-quark part is the renormalization of $C_{2q}$ and is contained in the $C_{2q}(\mu)$ of Eq.~(2) and in the
running of $v_e$ inside the box: the isovector $C_{2q}$ changes by $-8\%$ between tree level and $\mu$ (with the leading-log four-quark term), and the
running of $v_e$ adds $-9\%$. At zero momentum they give $R_A^{T=1}=-0.179$, against $-0.172$; the remainder is below
$0.03\ee$ in $\QW$. Only the many-quark part is added: $-0.15(57)\ee$. The many-quark entries above are those of
Ref.~\cite{Zhu:2000gn} (Table~I, on-shell angle $0.2230$), $-0.06(24)$ and $+0.01(14)$, rescaled by
$(1-4\times0.2230)/(1-4\times0.23122)=1.44$. In terms of the anapole strength $\bar a=(1-4\sh^2_Z)\,\delta g_A^{ep}$ the box is
$-1.78\times10^{-2}\,\bar a$. The $\Delta(1232)$ term is
$\kappa_\Delta\,d_\Delta$ with $\kappa_\Delta=-(2.0\pm0.6)\times10^{-6}/g_\pi$; with $d_\Delta=(-1.5\pm26)\,g_\pi$ from
Qweak~\cite{Qweak:2025loz} it is $+0.003\pm0.05\ee$.

\section*{S5. Uncertainty}

\begin{table}[htbp]
\caption{The uncertainty of $\QW=0.07121$, in units of $10^{-3}$, added in quadrature.}
\label{tab:Serr}
\begin{ruledtabular}
\begin{tabular}{lp{0.55\textwidth}r}
source & content & \\
\hline
$\gamma Z$ box below $\mu$ & half the lattice--dispersive difference and the input errors & $\pm0.40$\\
angle $\sh^2(M_Z)$ & its relation to $G_\mu$, $M_Z$ and $\alpha$ beyond the known orders: at our inputs the two-loop
evaluations give $0.23145$ to $0.23158$~\cite{Awramik:2006uz,Dubovyk:2019szj,Martin:2019lqd,Degrassi:2014sxa};
$\pm0.00005$, which drops out of $\delta_{2L}$ and of the angle P2 extracts & $\pm0.20$\\
vacuum polarization & lattice $\Delta\alpha^{(5)}_{\rm had}$ ($\pm0.07$) and $\hat\Pi^{(3)}_{\gamma\gamma}$ ($\pm0.04$), added linearly & $\pm0.11$\\
parameters & $M_Z$ ($\pm0.06$), $\alpha_s$ ($\pm0.04$), $M_t$ ($\pm0.04$) in the matching & $\pm0.08$\\
beyond two loops & three-loop terms; two-loop matrix elements below $\mu$, the largest
with two photons between the electron and a quark ($\approx+0.05$ with free quarks) and the box after the open contraction
of the four-quark operators ($\approx-0.02$) & $\pm0.08$\\
four-quark operators beyond LL & their $\mathcal O(\alpha\alpha_s)$ mixing (QCD of their closed loops beyond
$k_f$, of the open contraction and of the $W$ line), the two-loop anomalous dimension on their running coefficients, and their
$\mathcal O(\alpha_s)$ matching at $M_Z$; independent of the scheme only together (S3) & $\pm0.07$\\
running & $\mathcal O(\alpha\alpha_s^3)$, $\alpha_s$, $\alpha(M_Z)$ & $\pm0.03$\\
running $v_e$ inside the box & correlator, $C_{2q}$ factor, normalization & $\pm0.03$\\
$\mathcal O(\alpha\alpha_s)$ box constant & $\alpha_s$ at different scales at the two ends & $\pm0.03$\\
singlet axial current & its two-loop running, without the top-quark matching and the singlet part of the box in the same
scheme (S3) & $\pm0.007$\\
\hline
total without the $\gamma\gamma$ box & & $\pm0.48$\\
$\gamma\gamma$ box & many-quark $\delta g_A^{ep}$ ($\pm0.57$), $d_\Delta$ ($\pm0.05$) & $\pm0.57$\\
\hline
total & & $\pm0.75$
\end{tabular}
\end{ruledtabular}
\end{table}

Table~\ref{tab:Serr} lists the uncertainty of $\QW$. With one box input only: $\QW=0.07092\pm0.00031$ (lattice) and $0.07151\pm0.00043$ (dispersive), before the
$\gamma\gamma$ box; $\pm0.00065$ and $\pm0.00071$ with it. Not included: isospin-breaking and QED corrections to the lattice vacuum polarization beyond those of
Ref.~\cite{Conigli:2025qvh}.

\section*{S6. Cross-checks}

The two parts of the calculation were done independently. Table~\ref{tab:Schecks} lists the checks.

\begin{table}[htbp]
\caption{Checks of the two-loop calculation.}
\label{tab:Schecks}
\begin{ruledtabular}
\begin{tabular}{p{0.28\textwidth}p{0.66\textwidth}}
check & result\\
\hline
$\mu$ independence & at $\mu=1.41$, 2, 3 and 4~GeV, with the charm penguin at its running mass and with its
$\mathcal O(\alpha_s)$ term, $\QW$ changes by at most $0.03\ee$ (lattice box), $0.02\ee$ (midpoint) and $0.02\ee$
(dispersive); without the leading-log four-quark term the changes are $0.04$ to $0.06\ee$\\
scheme independence & S1 holds in the matching with the evanescent coefficients kept symbolic; the change of scheme
agrees with Ref.~\cite{Herrlich:1994kh}\\
gauge independence & $W$, $Z$ and photon gauge parameters, all eight chirality sectors\\
double poles & the one-loop anomalous dimension of the LEFT applied twice plus the running of $\alpha$, sector by sector\\
single poles & logarithms from one-loop quantities; the two-photon part of the two-loop anomalous dimension equals the
abelian limit of Ref.~\cite{Buras:1992tc} for both chiralities\\
$\mathcal O(\alpha\alpha_s)$ mixing & $-\alpha_s/\pi$ times the one-loop mixing of $C_{2q}$ into $C_{1q}$; the hard
$\gamma Z$ constant with one gluon cancels the one below $\mu$\\
QCD of the boxes & 138 one-gluon diagrams per quark reproduce the factors of Ref.~\cite{Erler:2003yk} with the finite
renormalization of Ref.~\cite{Larin:1993tq}\\
QCD of the top loop & reproduces $\delta\rho$ to $\mathcal O(\alpha\alpha_s^2)$ and the top-quark decoupling in $\sh^2$ (S2)\\
one-loop matching & reproduces Ref.~\cite{Erler:2003yk} term by term and the $\rho$ parameter of
Ref.~\cite{Czarnecki:1995fw} to sixteen digits; the $e\mu$ and $eb$ pairs reproduce the LEFT and the non-decoupling top
term of the $Zb_Lb_L$ vertex\\
M\o ller limit & with the quark replaced by an electron, the two-loop amplitudes equal the hard part of
Ref.~\cite{Czarnecki:2026fge}\\
running & two independent codings agree to $10^{-6}$ for the same input\\
low-energy side & two independent codings of Eq.~(2) agree to the last digit; the independent running, started from our
two-loop matching, reproduces $\QW$ to $0.001\ee$ once terms beyond the accuracy of the calculation are treated alike (S3)\\
\end{tabular}
\end{ruledtabular}
\end{table}

The two-loop anomalous dimension was compared source by source with the independent one. Applied at fixed order to the
tree-level coefficients between $M_Z$ and 2~GeV, the four-quark source agrees exactly. The charged-current source differs by a known scheme shift: here the
operator is the $W$ line shrunk to a point, whose photon penguin has an open quark line (\MSbar\ constant $\frac23$), while the basis
of Ref.~\cite{Aebischer:2025hsx} uses its Fierz form, a closed loop ($\frac53$); with the corresponding one-loop constant in $C_{2q}(M_Z)$
the two agree. The remainder, $-0.002\ee$ in $\QW$, is items (iii) and (iv) of S3.

\section*{S7. Relation to the one-loop formula}

With the inputs of the 2024 Review~\cite{ParticleDataGroup:2024cfk} in the one-loop terms of Eq.~(6) ($\sh^2(M_Z)=0.23147$,
$\rho_{NC}=1.00060$, $s_0^2=0.23873$, with the formula's angle lower by $(2/9)\alpha/\pi$~\cite{Erler:2013xha,Erler:2004in}),
Eq.~(2) gives $\delta_{2L}=(1.23\pm0.13)\ee$ with the midpoint box, $1.22\ee$ with the lattice box and $1.23\ee$ with
the dispersive box (Table~\ref{tab:Sd2L}). Eq.~(6) with $\delta_{2L}$ then gives $\QW=0.0717$ (dispersive) and $0.0712$ (lattice)
without the $\gamma\gamma$ box. Evaluated directly from Eq.~(2) with the same inputs at
$\mu=1.4$, 2 and 3~GeV, the result agrees with these to $0.02\ee$, apart from the factor $1+\Delta_e$ of Eq.~(6)
($-0.08\ee$, below). The difference from Eq.~(4) of the Letter comes
from these choices, in units of $10^{-3}$: the $\gamma\gamma$ box ($+0.15$); the dispersive box in place of the midpoint ($+0.30$); the
Review's $\sh^2(M_Z)=0.23147$ in place of $0.23152$ ($+0.20$); the Review's vacuum polarization ($\hat\Pi=3.665$) in place of the
lattice one ($+0.12$); the Review's angle at zero momentum in place of the one the LEFT runs to ($-0.07$); the reading of
the box below 2~GeV$^2$ ($-0.04$); the Bjorken series beyond one gluon above $\mu$ ($-0.05$); and $\Delta_e=-\alpha/2\pi$
($-0.08$). The last is the QED correction to the axial current of an electron at rest, which Eq.~(6) multiplies onto the
$C_{1q}$ part; Eq.~(2), with a massless electron, has none. The list adds to $+0.53$; the rest is the $-0.02$ between the
two evaluations, and rounding.

\begin{table}[htbp]
\caption{$\delta_{2L}$ by origin, in units of $10^{-3}$: what the one-loop formula, Eq.~(6), with the inputs of the 2024
Review lacks. The logarithms with a photon between the electron and a quark run from $M_Z$ to $Q_0^2=2$~GeV$^2$, below which
the $\gamma Z$ box takes over; the other logarithms run to the fermion masses. By kind (midpoint): two-loop electroweak terms
$1.426$, QCD $-0.227$, orders beyond two loops $0.059$, inputs of the formula $-0.032$. The uncertainty $\pm0.13$ combines
$0.108$ from the calculation (the four-quark class $0.070$, two photons below $\mu$ $0.047$, the region near $M_Z$ $0.030$,
three-loop terms $0.030$ and smaller items) and $0.080$ from the hadronic input of the box. Rows are rounded separately.}
\label{tab:Sd2L}
\begin{ruledtabular}
\begin{tabular}{lrrr}
 & midpoint & lattice & dispersive\\
\hline
two-loop matching at $M_Z$ & $0.108$ & $0.108$ & $0.108$\\
leading logarithms: the electron penguin with the running angle & $0.462$ & $0.462$ & $0.462$\\
leading logarithms: the rest (charged current, two photons) & $0.321$ & $0.321$ & $0.321$\\
next-to-leading logarithms & $-0.003$ & $-0.003$ & $-0.003$\\
logarithms beyond two loops & $0.059$ & $0.059$ & $0.059$\\
QCD in the matching and the running, beyond the formula & $-0.156$ & $-0.156$ & $-0.156$\\
QCD in the four-quark operators, leading logarithm & $-0.071$ & $-0.066$ & $-0.076$\\
$\gamma Z$ box below 2~GeV$^2$, complete couplings & $0.535$ & $0.519$ & $0.551$\\
$\gamma Z$ box above 2~GeV$^2$ & $0.029$ & $0.035$ & $0.024$\\
couplings of the formula ($\hat\alpha$, $\sh^2$, $\rho_{NC}$, $\Delta_e$) & $-0.057$ & $-0.057$ & $-0.057$\\
\hline
$\delta_{2L}$ & $1.226$ & $1.221$ & $1.231$
\end{tabular}
\end{ruledtabular}
\end{table}

\section*{S8. Inputs}

\begin{table}[htbp]
\caption{Numerical inputs.}
\label{tab:Sinputs}
\begin{ruledtabular}
\begin{tabular}{lll}
quantity & value & source\\
\hline
$G_\mu$ & $1.1663788\times10^{-5}$~GeV$^{-2}$ & \cite{ParticleDataGroup:2024cfk}\\
$M_Z$, $m_t$ (pole), $M_H$ & $91.1880$, $172.57$, $125.20$~GeV & \cite{ParticleDataGroup:2024cfk}\\
$\alpha_s(M_Z)$ & $0.1180(9)$ & \cite{ParticleDataGroup:2024cfk}\\
$m_b(m_b)$, $m_c(m_c)$ & $4.183$, $1.27$~GeV & \cite{ParticleDataGroup:2024cfk}\\
$\Delta\alpha^{(5)}_{\rm had}(M_Z^2)$ & $0.027813(48)$ & \cite{Conigli:2025qvh}\\
$\sh^2(M_Z)$, six quarks & $0.23152$ & from these inputs~\cite{Martin:2019lqd}\\
$\hat\Pi^{(3)}_{\gamma\gamma}(0)$, $\mu=2$~GeV & $3.715(15)$ & \cite{Conigli:2025qvh}\\
$\square^A_{\gamma Z}(E=0)$ & $4.60(21)$, $4.11(9)\ee$ & \cite{Erler:2019rmr,Zhang:2026utt}\\
$g_A$, $\Delta\Sigma$, $\Delta s$ & $1.2754$, $0.33(6)$, $-0.05(3)$ & \cite{ParticleDataGroup:2024cfk,FlavourLatticeAveragingGroupFLAG:2024oxs,HERMES:2006jyl}\\
$\delta g_A^{ep}$, many quarks & $0.11(43)$ & \cite{Zhu:2000gn,Liu:2007yi}\\
$d_\Delta$ & $(-1.5\pm26)\,g_\pi$, $g_\pi=3.8\times10^{-8}$ & \cite{Qweak:2025loz}\\
scales & $\mu=\mu_0=2$~GeV, $Q_0^2=2$~GeV$^2$ & \\
\end{tabular}
\end{ruledtabular}
\end{table}

The angle of the M\o ller calculation~\cite{Czarnecki:2026fge} is $\sh_Z^2=0.23122$, the \MSbar\ angle with the top
quark decoupled. With six quarks the evaluation of Ref.~\cite{Awramik:2006uz} gives $0.23140$ at the inputs used there and
$0.23148$ at ours; the difference is the lattice vacuum polarization. The remaining $0.00004$ to the $0.23152$ used here is
the difference between that evaluation and SMDR~\cite{Martin:2019lqd}, within the uncertainty of the angle in S5.

\bibliography{P2PRL}